\documentclass[twocolumn,english,aps,prd,reprint,floatfix,notitlepage,nofootinbib,preprintnumbers,superscriptaddress,longbibliography]{revtex4-1}
\ifdefined\XeTeXversion\else\pdfoutput=1\fi
\usepackage{lmodern}

\usepackage[T1]{fontenc}
\usepackage[utf8]{inputenc}
\usepackage{geometry}
\usepackage{subfigure,lmodern, amsmath,amssymb, graphicx, pifont, adjustbox, bm, xcolor}
\usepackage{amsfonts}
\usepackage{enumitem}
\usepackage{comment}
\usepackage{mathtools}
\usepackage{float}
\usepackage{slashed}
\usepackage{ragged2e}
\usepackage{array}
\usepackage{nameref}

\usepackage{hhline}

\makeatletter\g@addto@macro\bfseries{\boldmath}\makeatother

\makeatletter\newcommand{\labeltext}[2]{%
  \def\@currentlabel{#1}%
  \label{#2}%
}
\makeatother

\usepackage{stackengine}
\usepackage{esint}
\usepackage[unicode=true,pdfusetitle,
 bookmarks=true,bookmarksnumbered=true,bookmarksopen=false,
 breaklinks=false,pdfborder={0 0 1},backref=false,colorlinks=true]
 {hyperref}
\hypersetup{
 pdfauthor={Grant N. Remmen, Andrew Strominger},
 citecolor=black,linkcolor=black,urlcolor=black}

\newcommand{\appendixref}[1]{\hyperref[#1]{appendix~\ref{#1}}}
\def\equationautorefname~#1\null{eq.\,(#1)\null}
\ifdefined\XeTeXversion\else
\usepackage{breakurl}
\fi
\usepackage[hang,flushmargin]{footmisc} 
\allowdisplaybreaks
\makeatletter

\usepackage{etoolbox}
\robustify{\int}
\robustify{\eqref}

\apptocmd{\thebibliography}{%
  \justifying
  \setlength{\leftskip}{7.4mm}%
  \everydisplay\expandafter{%
    \the\everydisplay
    \displayindent=\leftskip
    \displaywidth=\dimexpr
      \columnwidth-\leftskip-\rightskip\relax
  }%
}{}{}
 
 \usepackage{relsize}
\usepackage{babel}

\makeatletter
\def\simgt{\mathrel{\lower2.5pt\vbox{\lineskip=0pt\baselineskip=0pt
           \hbox{$>$}\hbox{$\sim$}}}}
\def\simlt{\mathrel{\lower2.5pt\vbox{\lineskip=0pt\baselineskip=0pt
           \hbox{$<$}\hbox{$\sim$}}}}
\makeatother

\usepackage{changepage}

\newcommand{\be}{\begin{equation}}
\newcommand{\ee}{\end{equation}}
\newcommand{\bea}{\begin{eqnarray}}
\newcommand{\eea}{\end{eqnarray}}

\newcolumntype{P}[1]{>{\centering\arraybackslash}p{#1}}

\usepackage{fix-cm}

\begin{document}

\title{Bootstrapping the $N$-Point String Amplitude 
}
\author{Grant N.~Remmen}
\affiliation{Harvard University, Cambridge, MA, United States} 

\author{Andrew Strominger}
\affiliation{Harvard University, Cambridge, MA, United States} 
\affiliation{OpenAI, San Francisco, CA, United States}

\begin{abstract} 

\noindent We find a small set of bootstrap assumptions that uniquely output the $N$-point tree-level scattering amplitudes of open string theory.
The assumptions are a set of zeros of the amplitude connected to gauge invariance, 
a monotonicity condition in terms of the planar kinematics, and maximal exponential softness for four-point scattering consistent with EFT considerations as  naturally expressed in the celestial basis. 
From these requirements, the full structure of the Koba--Nielsen integral defining the amplitude emerges at arbitrary multiplicity.

\noindent 
\end{abstract}
\maketitle


\tableofcontents 

\section{Introduction}
How much of the  structure of perturbative string theory can be deduced from bottom-up reasoning and a few minimal assumptions?  Many other theories that play a central role in our understanding of nature---including general relativity, Yang--Mills theory, and the chiral Lagrangian---can be uniquely specified via some minimal set of assumptions,  e.g., soft theorems and gauge invariance~\cite{Weinberg:1965rz,Deser:1969wk,Cheung:2014dqa}.
In these cases, bootstrap arguments fix the amplitudes at {\it all multiplicity}, that is, for an arbitrary number of ingoing and outgoing particles. 
The question of whether and how this can be accomplished for string theory is of great interest for understanding the space of possible high-energy completions of gravity. 

The (reduced) Veneziano amplitude  of the open string,
\be
A_4^{\rm str} = \frac{\Gamma(-s)\Gamma(-t)}{\Gamma(-s-t)},\label{eq:A4str} 
\ee
was famously postulated via a bootstrap as a well-behaved tree amplitude for an infinite tower of states of evenly spaced spins and squared masses~\cite{Veneziano}. However, the  question of uniqueness has not been completely answered.
Indeed, deformations of the open string have been constructed~\cite{Gross:1969db,Coon:1969yw,Arkani-Hamed:2023jwn,Cheung:2022mkw,Cheung:2023adk,Cheung:2023uwn,Cheung:2024uhn,Cheung:2024obl,Maldacena:2022ckr,Haring:2023zwu}, some of which share many features  with Eq.~\eqref{eq:A4str}, including dual resonance, perturbative unitarity, and exponential softness.
Recently, the converse problem has been systematically pursued, with a set of bootstrap assumptions proposed in Ref.~\cite{Cheung:2025tbr}, including  ultrasoft behavior in the high-energy limit along with a minimality requirement for the zeros of the residues.
From these criteria, Ref.~\cite{Cheung:2025tbr} (see also Refs.~\cite{Cheung:2024uhn,Cheung:2024obl}) uniquely fixed the amplitude of the open string at four- and five-point, along with the closed string at four-point, with the spectrum and dynamics output from the bootstrap.
Other approaches to the bootstrap problem~\cite{Huang:2020nqy, Guerrieri:2021ivu, Geiser:2022icl, Geiser:2022exp, Huang:2022mdb, Bhardwaj:2024klc,  Jepsen:2023sia,  Gadde:2025fil,Figueroa:2022onw,Bhardwaj:2022lbz, Geiser:2023qqq, Caron-Huot:2016icg, Sever:2017ylk, Jepsen:2025baw, Huang:2022mdb, Elvang:2026pmc, Wan:2026pjq, Albert:2024yap, Boisvert:2026sfh} have included a unique derivation of the open string amplitude at four-point using stringy inputs, such as bounding its low-energy expansion using supersymmetry (and other constraints)~\cite{Elvang:2026pmc,Huang:2026ghg} or monodromy~\cite{Wan:2026pjq}. Other works~\cite{Albert:2024yap,Boisvert:2026sfh,Wan:2026zss} have further explored where the string is located in the space of effective field theories (EFTs).\footnote{In Ref.~\cite{Caron-Huot:2016icg}, the asymptotic form of the four-point Veneziano amplitude was bootstrapped, but that paper is now known to contain a technical error in the proof~\cite{Haring:2023zwu}.}

Common to all prior bootstrap investigations is that general multiplicity---allowing an arbitrary number $N$ of particles to interact---remains a frontier. The amplitudes of string theory for all $N$~\cite{Koba:1969rw,Arkani-Hamed:2024nzc} are not known to emerge from any extant bootstrap construction without assuming the spectrum and detailed properties of the string~\cite{Moore:1994addendum,Boels:2014dka,Cao:2026ytl}.
The full $N$-point tree-level amplitude for massless particles arguably constitutes a complete definition of the perturbative theory within this sector, since all three-point couplings and degeneracies of massive states that couple at tree level should in principle be deducible from the $N$-particle massless amplitude via factorization~\cite{Aldazabal:1987vso}.
Given this data, one could then  construct amplitudes  for arbitrary external states.
This makes the question of whether it is possible to bootstrap the massless amplitude at arbitrary multiplicity not merely academic, but crucial to fixing a bootstrap definition of string theory.
In parallel with recent bootstrap efforts, there has in the past two years been a surge in interest in constraining higher-point amplitudes via new constructions that generalize traditional four-point positivity bounds~\cite{Arkani-Hamed:2023jwn,Cheung:2025nhw,Basile:2026gnd}. These  can even be used to constrain various proposed deformations of the string.

The present work begins to fill this gap with an all-multiplicity bootstrap for the   open string S-matrix based on a minimal set of assumptions. Following some preliminaries, in Sec.~\ref{sec:assumptions} we present our bootstrap assumptions. Roughly, these are the use of color-ordered scalar amplitudes obtained by the transmutation of vectors as in Ref.~\cite{Cheung:2017ems}, a complete monotonicity constraint  in the space of kinematic invariants as in  Ref.~\cite{Henn:2024qwe}, and  maximal exponential softness for the four-point amplitude. In Sec.~\ref{sec:4pt} we show that these criteria generate the linear string spectrum and the precise form of the four-point Veneziano amplitude.  Finally, in Sec.~\ref{sec:npt} we derive a recursion relation, from which we show that our bootstrap assumptions uniquely determine the $N$-point planar color-ordered open string amplitude, with the full structure of the Koba--Nielsen integral~\cite{Koba:1969rw} emerging as an output of our bootstrap.

\section{Preliminaries}
We consider amplitudes $A_N$ describing the planar, tree-level $N$-point scattering of massless colored scalars obtained by descent from gauge bosons as in Ref.~\cite{Cheung:2017ems}. Tree amplitudes are meromorphic functions of  the kinematic invariants,
\be X_{i,j} = (p_i + p_{i+1}+\cdots + p_{j-1})^2, \ee
in terms of which
\be
-2p_i \cdot p_j = X_{i,j} + X_{i+1,j+1} - X_{i,j+1} - X_{i+1,j}. \label{eq:pipj}
\ee
We work in mostly-plus metric signature throughout. A color-ordered, tree-level, planar amplitude has poles only when the $X_{i,j} = -m^2$ for some exchanged state of mass $m$. The on-shell condition for the external states fixes $X_{i,i+1} = p_i^2 = 0$. 
All indices are defined mod $N$, and
we use the label $I$ to run over the $N(N-3)/2$ planar invariants.\footnote{As usual, we treat the planar Mandelstam invariants as the formal variables of our kinematic space, modulo momentum conservation and the on-shell conditions, before imposing dimension-dependent Gram relations.} At $N=4$, the usual Mandelstam variables are \be s = -X_{1,3},~~t = -X_{2,4}.\ee
By unitarity, $N$-point amplitudes must factorize when any massless intermediate state goes on-shell ($X_I \rightarrow 0$): in the limit, the $N$-point amplitude equals a product of $N_1$-point and $N_2$-point amplitudes, for $N_1 + N_2 = N+2$, times the $1/X_I$ propagator.

Without loss of generality, we absorb the overall coupling into the definition of the amplitude, so that the three-point coupling is unit-normalized. The low-energy expansion of the four-point amplitude becomes 
\be
A_4(s,t) = -\frac{1}{s} - \frac{1}{t} + B(s,t) \label{eq:Mreg}
\ee
for $B(s,t)$ regular near $s=t=0$.
Since by Eq.~\eqref{eq:Mreg} we have $A_3 = 1$, factorization implies
\be 
\lim_{X_{i,i+2}\rightarrow 0} X_{i,i+2} A_N = A_{N-1},\label{eq:factorization}
\ee
where the planar variables in $A_{N-1}$ are inherited from those in $A_N$ in the $X_{i,i+2} \rightarrow 0$ limit.

\section{Assumptions}\label{sec:assumptions}
The assumptions for our bootstrap are as follows:
\begin{enumerate}[label=\textup{(}\roman*\textup{)}]
\item Gauge Theory Descent: The scalar amplitudes descend from gauge-theory amplitudes via transmutation operators associated with the double copy  as in Ref.~\cite{Cheung:2017ems}.\label{cond1}
\item Complete Monotonicity: The amplitude is a completely monotonic function of the planar Mandelstam variables in the sense specified in Refs.~\cite{Choquet,Kozhasov,Henn:2024qwe,Widder,CapacitiesChoquet}. \label{cond2}
\item Maximal Exponential Softness: The four-point amplitude falls off like $e^{h s}$ for hard scattering, where $h$ is the function that, integrated over unphysical scattering angles $\cos\theta>1$, attains the maximal averaged value compatible with the EFT expansion of the amplitude and with the preceding two assumptions, so that exponential softness for $s,t<0$ is as fast as possible. \label{cond3}
\end{enumerate}
We make no assumption about high-energy softness for $N>4$, nor do we assume any further structure of string theory such as Regge limits or mass spectra. 

Remarkably, we will find that these three assumptions imply the full structure---including the spectrum and Koba--Nielsen integral---of the $N$-point string amplitude.
Before proving this uniqueness result from the bootstrap, let us further expand on each of our assumptions.

\subsection{Gauge Theory  Descent}
 Gauge Theory  Descent, assumption~\ref{cond1} in our bootstrap, implies that our colored scalar amplitudes are proxies for some amplitudes describing the scattering of gauge bosons, related by the transmutation operators of Ref.~\cite{Cheung:2017ems}, which convert colored vectors into colored scalars.\footnote{Such relations are widespread among planar scattering processes, and link the amplitudes of Born--Infeld photons to the nonlinear sigma model, as well as the open superstring amplitudes to their $Z$-theory cousins~\cite{Carrasco:2016ldy}.} A consequence of  Gauge Theory Descent is that our single species of massless colored scalar comprises the only massless state exchanged in our tree-level planar amplitudes, just as is the case for gauge bosons. In principle, we might have eliminated this assumption altogether by computing gauge theory amplitudes directly, but that would require grappling with different polarization structures.

As we show in App.~\ref{app:gauge}, Gauge Theory Descent implies a constraint on the scalar amplitude on certain kinematics referred to as ``skinny zeros,''\footnote{This locus imposes fewer kinematic constraints than a soft limit, which would also set $p_1 \cdot p_2=-p_1 \cdot p_N$ to zero.}
\be 
\begin{aligned}
A_N(X) &= 0\;\;\;{\rm when}
\\p_1 \cdot p_3 &= p_1 \cdot p_4 = \cdots = p_1 \cdot p_{N-1} = 0, \label{eq:u0n}
\end{aligned}
\ee
defined at generic points away from poles. As noted in Ref.~\cite{Zeros}, a large variety of theories---from pions, to Yang--Mills, to the string---obey Eq.~\eqref{eq:u0n}.
In terms of the low-energy expansion in Eq.~\eqref{eq:Mreg}, Eq.~\eqref{eq:u0n} enforces that
\be 
B(s,-s)=0\label{eq:u0}
\ee
at $s\neq 0$.\footnote{Another way of justifying the four-point zero at $s+t=0$ is via supersymmetry: if $A$ is to correspond to a supersymmetric amplitude, with the universal kinematic prefactor dressing ${\cal F}^4/u$, which allows Eq.~\eqref{eq:Mreg} to match Yang--Mills in the infrared, we must have $B(s,-s)=0$ to prevent spurious $u$-channel poles, which are forbidden for the planar amplitude.}

\subsection{Complete Monotonicity }
Completely monotonic functions show up in many scattering amplitudes, motivating this condition as a bootstrap assumption, e.g., Ref.~\cite{Henn:2024qwe}.
It requires that $A_N(X)$ is a completely monotonic function of the $X_I$, meaning that $[\prod_I (-\partial_{X_I})^{n_I}]A_N(X) \geq 0$ for all $X_I >0$ and integers $n_I \geq 0$.
Completely monotonic functions have been well studied in the mathematical literature~\cite{Choquet,Kozhasov,Widder,CapacitiesChoquet}, and one can show that a function is completely monotonic if and only if it has an integral representation as a Laplace transform over a nonnegative measure,\footnote{As reviewed in Ref.~\cite{Henn:2024qwe}, this is a consequence of the Bernstein--Hausdorff--Widder--Choquet theorem~\cite{Widder,CapacitiesChoquet}. A motivation for this form of the amplitude comes from the Schwinger trick, where for ${\rm Re}(s-m^2)<0$ we can write a propagator as such an integral,
\begin{equation*} 
\frac{1}{m^2 - s} = \int_0^\infty {\rm d}\nu(x)\,e^{s x} ,
\end{equation*}
for the measure ${\rm d}\nu(x) = e^{-m^2 x}{\rm d}x$.}
\be
A_N(X) = \int_{x_I\geq  0} {\rm d}\mu_N(x_I)\,e^{- X_I x_I},\;\;\;{\rm d}\mu_N(x_I)\geq 0,\label{eq:measn}
\ee
where the integral is over the all-positive orthant in the space of $x_I$. In particular, the four-point amplitude can be written as
\be
A_4(s,t) = \int_{x,y\geq 0} {\rm d}\mu(x,y)\, e^{sx+ty}. \label{eq:meas4}
\ee
These integrals converge when ${\rm Re}\,X_I\,{>}\,0$ (that is, ${\rm Re}\, s,\,{\rm Re}\,t\,{<}\,0$), dubbed the Euclidean region, and are defined by analytic continuation elsewhere.

\subsection{Exponential Softness}

Our final bootstrap assumption~\ref{cond3} concerns exponential softness in the hard scattering limit.
Of course, a hallmark of string amplitudes themselves is their superpolynomial softness at high energies, which it will be instructive to briefly review.
While exponential suppression of the nonperturbative amplitude is expected in the deep ultraviolet due to black hole arguments~\cite{Arkani-Hamed:2020gyp,Giddings:2007qq}, tree-level string amplitudes famously satisfy this criterion as well. For $\omega^2 = s$ in the upper half-plane, in the large-$\omega$ limit one has
\be
\begin{aligned}
\log A_4^{\rm str} &= H(z)\omega^2 + \cdots, \;\;\;{\rm for}
\\
H(z) &= z\log(-z) + (1-z)\log(1-z),
\end{aligned}\label{eq:A4hard}
\ee
with $z = -t/s = (1-\cos\theta)/2$. 
For real scattering, which corresponds to $\omega^2 > 0$ and $0<z<1$, one has ${\rm Re}\,H(z) < 0$, so the fixed-angle amplitude is exponentially suppressed away from resonance poles.
Further, in the $s,t<0$ region where the Euler beta integral converges, corresponding to $\omega^2,z<0$, one has $H(z)>0$, so again the amplitude in Eq.~\eqref{eq:A4hard} is exponentially suppressed.

We will therefore require per assumption~\ref{cond3} that our unknown amplitude is exponentially soft in the hard scattering limit, analogously with Eq.~\eqref{eq:A4hard}, but with some unknown exponential envelope $h(z)$,
\be
\log A_4(\omega^2, -z\omega^2) = h(z)\omega^2 + \cdots.\label{eq:exp}
\ee
We assume ${\rm Re}\,h(z)<0$ in the physical region $0<z<1$ and ${\rm Re}\,h(z)>0$ when $z<0$, corresponding to the Euclidean $s,t<0$ region.
These signs are motivated so that the amplitude is exponentially soft at high energies for both the physical and Euclidean regions,  as is the case for the string in Eq.~\eqref{eq:A4hard}.
Indeed, for $\omega^2<0$ and $z<0$ so that $s,t<0$ as needed for convergence of Eq.~\eqref{eq:meas4}, we see that $A_4 > 0$ since ${\rm d}\mu(x,y) \geq 0$, which implies that $h(z)$ is real for $z<0$. 

The need for exponential softness suggests the usefulness of  the celestial amplitude, where the condition is ``baked in'' as it is required for the existence of the Mellin transform~\cite{Arkani-Hamed:2020gyp}. 
The celestial amplitude, as a function of $\beta$ and position $z$ on the celestial sphere, is given by the Mellin transform over $\omega=\sqrt{s}$ at fixed $z = -t/s$~\cite{Pasterski:2017ylz},
\be 
M_4(\beta,z) = \int_0^\infty \frac{{\rm d}\omega}{\omega}\omega^\beta A_4(\omega^2,-z\omega^2).\label{eq:A}
\ee
The parameter $z$ defines a position on the celestial sphere at null infinity, and $\beta$ defines a sum of conformal dimensions. Note that the contour over positive $\omega$ is taken above the poles, which with restored $i\epsilon$ appear infinitesimally below the positive real axis. The integral is defined for ${\rm Re}\,\beta>2$ and via analytic continuation elsewhere.

Given exponential softness, the celestial amplitude has poles only at negative even integer $\beta$ corresponding to the terms in the EFT expansion at $O(\omega^{2m})$, $m\geq1$~\cite{Arkani-Hamed:2020gyp}.\footnote{The one exception is the pole at $\beta=2$ associated with the $1/s$ and $1/t$ massless exchange terms. }
The resulting celestial amplitude has a nice expression in terms of the measure integral in Eq.~\eqref{eq:meas4}, which we obtain by rotating the contour of the Mellin transform to the imaginary $\omega$ axis and performing the integral,
\be
M_4(\beta,z) = \frac{1}{2}\Gamma(\beta/2) e^{i\pi \beta/2} \int_{x,y\geq 0} \frac{{\rm d}\mu(x,y)}{(x-z y)^{\beta/2}}.\label{eq:Ahat}
\ee
See App.~\ref{app:celestialmeasure} for a detailed derivation.
In terms of the celestial amplitude, the exponential envelope function in Eq.~\eqref{eq:exp} becomes just
\be 
h(z) = \lim_{\beta\rightarrow+\infty} \left[\frac{e^{-i\pi\beta/2}M_4(\beta,z)}{\Gamma(\beta/2)}\right]^{-2/\beta},
\label{eq:h}
\ee
again derived in App.~\ref{app:celestialmeasure}. Here $z<0$, and the limit is along real $\beta>2$, so the quantity in brackets is positive by Eq.~\eqref{eq:Ahat}. Crossing symmetry sends $z\rightarrow 1/z$ and $\omega^2 \rightarrow -z\omega^2$; implementing this change of variables in Eq.~\eqref{eq:exp}, one finds the identity
\be
h(z) = -z\,h(1/z). \label{eq:hcross}
\ee
We now define a celestially-averaged exponential softness envelope, integrating over all $z$ in the Euclidean region,
\be 
\langle h\rangle = \int_{-\infty}^0 \frac{{\rm d}z}{-z(1-z)}h(z).\label{eq:hav}
\ee
By Eq.~\eqref{eq:hcross}, the integrand is invariant under crossing symmetry.
We show below  that, given assumptions \ref{cond1} and \ref{cond2}, $\langle h\rangle$ is automatically upper-bounded by a Wilson coefficient in the low-energy expansion in Eq.~\eqref{eq:Mreg}, setting a limit to how fast the four-point amplitude can exponentially decay in the ultraviolet.
Demanding saturation of this bound, i.e.,  Maximal Exponential Softness, is our final assumption \ref{cond3}.

\section{Four-Point Uniqueness}\label{sec:4pt}
Let us now use our bootstrap criteria and see how they can uniquely fix an amplitude, without assuming any spectra or dynamics.

\subsection{Constraining the measure}\label{sec:constraining4}
Complete Monotonicity, assumption~\ref{cond2} in our bootstrap, implies the amplitude can be written as an integral over some measure ${\rm d}\mu(x,y)$.
Let us use Gauge Theory Descent  to deduce a constraint on this unknown measure.
We approach the $s+t=0$ kinematic locus, where $A_4$ vanishes by Eq.~\eqref{eq:u0}, along the line  $s = -\epsilon-ik$ and $t=-\epsilon+ik$ through the Euclidean region where ${\rm Re}\,s,{\rm Re}\,t<0$. On these kinematics, by Eqs.~\eqref{eq:Mreg} and \eqref{eq:u0}, $A_4$ becomes $2\epsilon/(\epsilon^2+k^2) + O(\epsilon)$, so 
\be
\lim_{\epsilon\rightarrow 0^+} A_4(-\epsilon-ik,-\epsilon+ik) = 2\pi \delta(k). \label{eq:M4delta}
\ee
The delta function refines our original requirement in Eq.~\eqref{eq:u0} that $A_4(s,-s) = 0$, which applies for $s \neq 0$. 
This is akin to the delta-function support of otherwise vanishing single-minus amplitudes in gauge theory and gravity~\cite{Guevara:2026qzd,Guevara:2026qwa}.
Defining new variables for Eq.~\eqref{eq:measn}, 
\be
r = x-y \;\;\; \text{and} \;\;\; \hat x = x+y, \label{eq:vars4}
\ee
on our chosen kinematics we have
\be 
A_4 = \int_{x,y\geq 0} e^{-ikr -\epsilon \hat x} {\rm d}\mu(x,y).\label{eq:M4Fourier}
\ee
Putting together Eqs.~\eqref{eq:M4delta} and \eqref{eq:M4Fourier}, by uniqueness of Fourier transforms, nonnegativity of the measure, and the monotone convergence theorem for the limit $\epsilon\rightarrow 0^+$, we have a constraint on our unknown measure ${\rm d}\mu(x,y)$,
\be
\int_{x,y\geq 0} \phi(x-y)\,{\rm d}\mu(x,y) = \int_{r\in\mathbb{R}} \phi(r)\,{\rm d}r\label{eq:int}
\ee
for an arbitrary test function $\phi$. See App.~\ref{app:measure} for details.

\subsection{Bounding the ultraviolet envelope}
Let us now find a way to relate the unknown measure to something more physical: the EFT expansion.
By assumption~\ref{cond1}, Eq.~\eqref{eq:u0n} guarantees that the EFT expansion in Eq.~\eqref{eq:Mreg} must go like $B(s,t) = g(s+t)+\cdots$.
We can write the Wilson coefficient $g$ as
\be
g = \lim_{\epsilon\rightarrow 0^+} \frac{1}{2\epsilon}\left[\frac{2}{\epsilon} - A_4(-\epsilon,-\epsilon) \right].
\ee
By Eq.~\eqref{eq:int}, $\int_{x,y\geq 0} e^{-\epsilon |r|} {\rm d}\mu(x,y) = 2/\epsilon$, and by Eq.~\eqref{eq:measn}, $A_4(-\epsilon,-\epsilon) = \int_{x,y\geq 0} {\rm d}\mu(x,y) e^{-\epsilon(x+y)}$.
Thus, we have
\be
\begin{aligned}
g &= \lim_{\epsilon\rightarrow 0^+} \frac{1}{2\epsilon}\int_{x,y\geq 0}\left(e^{-\epsilon|r|} - e^{-\epsilon(x+y)}\right){\rm d}\mu(x,y)
\\ &= \int_{x,y\geq 0} \!\!\!\min(x,y)\,{\rm d}\mu(x,y)= 2\int_{x>y\geq 0}\!\!\! y\,{\rm d}\mu(x,y),\label{eq:g}
\end{aligned}
\ee
where in going from the first line to the second we used the monotone convergence theorem, since the integrand is nonnegative, pointwise convergent, and monotonic as $\epsilon\rightarrow 0^+$. 
In the final equality, we used $s\leftrightarrow t$ crossing symmetry, which implies ${\rm d}\mu(x,y) = {\rm d}\mu(y,x)$, allowing us to take any integral with a symmetric integrand over the positive $(x,y)$ quadrant to simply be twice the integral over the region $x>y\geq 0$.\footnote{By Eq.~\eqref{eq:int}, ${\rm d}\mu(x,y)$ has a measure-zero fraction of its support on the $x=y$ line, so we can restrict to the $x>y$ half of the domain with impunity.}
\enlargethispage{2\baselineskip} 

Next, we can relate the exponential envelope $h(z)$ to the measure. Since for $z< 0$ the integrand of the celestial amplitude in Eq.~\eqref{eq:Ahat} has nonnegative denominator, and since ${\rm d}\mu(x,y)\geq 0$, the large-$\beta$ limit is dominated by where $x- z y$ is minimized in the domain of support $\mu$ for the measure in the $(x,y)$ plane, so
\be 
h(z) = \inf_{(x,y)\in \mu} (x-z y).\label{eq:hinf}
\ee
The relation in Eq.~\eqref{eq:hinf} can also be obtained directly from assumption~\ref{cond2}, via the positive Laplace form of the amplitude in Eq.~\eqref{eq:meas4}.\footnote{\label{fn:hinf}We can actually derive Eq.~\eqref{eq:hinf} without the contour rotation that led to Eq.~\eqref{eq:Ahat} and therefore {\it without} the assumption of exponential softness throughout the rotation that we invoked in App.~\ref{app:celestialmeasure}. Let us fix $z<0$ and write $\omega^2 = -w^2 \leq -1$. Since $x-zy\geq \inf_{(x,y)\in \mu}(x-zy)$ for all $(x,y)\in\mu$, rearranging and integrating over ${\rm d}\mu$ using Eq.~\eqref{eq:meas4} gives 
\begin{equation*}
A_4(-w^2,zw^2)\leq A_4(-1,z)\exp[-(w^2-1)\inf_{(x,y)\in\mu}(x-zy)]. 
\end{equation*}
Taking the logarithm, dividing by $-w^2$, sending $w\rightarrow\infty$, and using the definition of $h(z)$ in Eq.~\eqref{eq:exp} yields $h(z)\geq \inf_{(x,y)\in\mu}(x-zy)$.
On the other hand, for the region $x-zy \leq h(z)-\epsilon$ for fixed $\epsilon>0$, we have, by Eq.~\eqref{eq:meas4} and positivity of the measure, 
\begin{equation*}
\begin{aligned}
A_4(-w^2,zw^2) &\geq \int_{x-zy\leq h(z)-\epsilon} e^{-w^2(x-zy)}{\rm d}\mu(x,y)
\\& \geq e^{-w^2(h(z)-\epsilon)}\int_{x-zy\leq h(z)-\epsilon}{\rm d}\mu(x,y).
\end{aligned}
\end{equation*}
Multiplying through by $\exp[w^2(h(z)-\epsilon)]$ and using the definition of $h(z)$ in Eq.~\eqref{eq:exp} to write $A_4(-w^2,zw^2) = e^{-w^2 h(z)+o(w^2)}$ at large $w$, in little-$o$ notation, we find that the total measure in the region $x-zy \leq h(z)-\epsilon$ is bounded by
\begin{equation*}
\int_{x-zy\leq h(z)-\epsilon}{\rm d}\mu(x,y) \leq e^{-\epsilon w^2+o(w^2)}.
\end{equation*}
Since the left-hand side is $w$-independent, we take the large-$w$ limit, under which the right-hand side vanishes.
Hence $h(z)\leq \inf_{(x,y)\in \mu}(x-zy)$.
We have thus sandwiched $h(z)$, allowing us to recover Eq.~\eqref{eq:hinf} using only the assumption of exponential softness in the Euclidean region.
}
For $z\leq-1$, crossing symmetry allows us to consider half of the domain, $\mu_+ = \mu|_{x>y}$, since one has $x-zy \leq y-zx$ for $x>y$ and $z\leq -1$, so the infimum picks out a point on the (closure of the) $x>y$ side.
That is, for all $(x,y)\in \mu_+$ and $z \leq -1$, we have $h(z)\leq x -z y$.\footnote{By the behavior of $h(z)$ under crossing symmetry in Eq.~\eqref{eq:hcross} and the crossing invariance of the integrand in Eq.~\eqref{eq:hav}, the $z\leq -1$ region contributes half of $\langle h\rangle$. Restricting to $x>y$ and $z\leq -1$, the corresponding factors of $2$ are restored in the integrals in Eqs.~\eqref{eq:g} and \eqref{eq:kappa}. } We can therefore choose $z = -e^{r/\alpha}$ for $\alpha>0$ an arbitrary constant and $r=x-y$ as before. By algebra, for $x>y$ we then have:
\be 
\frac{h(-e^{r/\alpha})}{1+e^{r/\alpha}} \leq y + \frac{r}{1+e^{r/\alpha}}.\label{eq:ineq}
\ee
Defining
\be
\kappa = 2\int^{-1}_{-\infty} \frac{{\rm d}z}{-z(1-z)}\log(-z) = \frac{\pi^2}{6}\label{eq:kappa}
\ee
and integrating Eq.~\eqref{eq:ineq} using Eq.~\eqref{eq:int} and the EFT-integral relation in Eq.~\eqref{eq:g}, we obtain an inequality on our celestially-averaged envelope $h$, 
\be
\langle h\rangle \leq \frac{g}{\alpha} + \kappa \alpha. \label{eq:ineqh}
\ee
Marginalizing over all $\alpha$, Eq.~\eqref{eq:ineqh} is equivalent to
\be 
\langle h\rangle \leq 2 \sqrt{\kappa g}.\label{eq:ineqfinal}
\ee
That is, the average exponential falloff is upper bounded in terms of the EFT coefficient.\footnote{We can be yet more general, introducing an arbitrary crossing-symmetric weight $W(z) = W(1/z)$ into the definition of our celestially-averaged exponential envelope,
\begin{equation*}
\langle h\rangle_W = \int_{-\infty}^0 \frac{{\rm d}z}{-z(1-z)} h(z) W(z),
\end{equation*}
where $W$ is nonnegative, positive almost everywhere, and such that the integral converges. We then find that 
\begin{equation*}
\langle h\rangle_W \leq \frac{g_W(\alpha)}{\alpha} +\kappa_W \alpha,
\end{equation*}
where we have generalized Eqs.~\eqref{eq:g} and \eqref{eq:kappa} with $W$, defining 
\begin{equation*}
g_W(\alpha) = 2\int_{x>y\geq 0} W(-e^{r/\alpha})y\,{\rm d}\mu(x,y) 
\end{equation*}
and 
\begin{equation*}
\kappa_W =  2\int^{-1}_{-\infty} \frac{{\rm d}z}{-z(1-z)}W(z)\log(-z),
\end{equation*}
where again we require that $W$ allows the integrals to converge.
Then simply demanding that the new inequality above for $\langle h\rangle_W$ is saturated, i.e., that it is an equality for some value of $\alpha = \alpha'$, the entire rest of the argument goes through precisely as in the main text, and we uniquely recover the string amplitude for {\it arbitrary} choice of weight $W$.}
We note that only a nonnegative EFT coefficient $g>0$ is consistent with our bootstrap assumptions \ref{cond1} and \ref{cond2}, which lead to the manifestly positive expression in Eq.~\eqref{eq:g}. 

\subsection{Maximizing the exponential falloff}
Let us now invoke our final bootstrap assumption~\ref{cond3} demanding Maximal Exponential Softness of $A_4$ at fixed EFT coefficient $g$. This means saturating the bound in Eq.~\eqref{eq:ineqfinal}, so there is some value of $\alpha$, which we dub $\alpha'$, for which Eq.~\eqref{eq:ineqh} is an equality.
Since ${\rm d}\mu(x,y)\geq 0$, it follows that the integrand-level inequality in Eq.~\eqref{eq:ineq} is saturated, so by Eq.~\eqref{eq:hinf} the quantity $x+e^{r/\alpha'}y$ is minimized, among all $(x,y)\in \mu_+$, on the line where $x-y=r$.
Some algebra therefore implies that, for $r_2>r_1$,
\be 
\frac{e^{r_1/\alpha'}}{1+e^{r_1/\alpha'}} \leq \frac{x(r_2)-x(r_1)}{r_2-r_1} \leq \frac{e^{r_2/\alpha'}}{1+e^{r_2/\alpha'}}. \label{eq:sandwich}
\ee
We thus have $x'(r) = e^{r/\alpha'}/(1+e^{r/\alpha'})$, which implies that $e^{-x(r)/\alpha'} + e^{-y(r)/\alpha'} = {\rm constant} = e^{-y_{\min}/\alpha'}$, finding the latter by evaluating $r\rightarrow\infty$ and writing $y_{\min} = \inf_\mu y \geq 0$. Since $e^{-t_0 y} \leq e^{-t_0 y_{\min}}$ for $t_0>0$, we have $A_4(s,t-t_0) \leq e^{-t_0 y_{\min}} A_4(s,t)$ by Eq.~\eqref{eq:meas4} for $s,t < 0$. Fixing the massless pole in $s$ to have residue $1$ as in the EFT expansion in Eq.~\eqref{eq:Mreg} then gives $1\leq e^{-t_0 y_{\min}}$, so $y_{\min} =0$. The support of ${\rm d}\mu(x,y)$ is hence confined to the following line in the $(x,y)$ plane: 
\be
e^{-x/\alpha'} + e^{-y/\alpha'} = 1. \label{eq:expxy}
\ee
Our integral for the amplitude in Eq.~\eqref{eq:measn} therefore becomes one-dimensional, with its measure fixed using the result of Eq.~\eqref{eq:int},
\be
A_4 = \int_{r\in\mathbb{R}} {\rm d} r(1+e^{r/\alpha'})^{\alpha' s} (1+e^{-r/\alpha'})^{\alpha't} ,
\ee
which upon redefining our variable via $r = \alpha' \log\left(\frac{1-u}{u}\right)$  becomes
\be
\begin{aligned}
A_4(s,t) &= \alpha' \int_0^1{\rm d}u\, u^{-\alpha' s - 1}(1-u)^{-\alpha't - 1} \\& = \alpha' \frac{\Gamma(-\alpha' s)\Gamma(-\alpha' t)}{\Gamma(-\alpha' s - \alpha' t)},
\end{aligned}
\ee
precisely the four-point string amplitude.
The value $\alpha'$ of the parameter $\alpha$ that achieves the saturation of Eq.~\eqref{eq:ineqh} has become the Regge slope; we choose units of momenta such that $\alpha'=1$ hereafter.

\section{\texorpdfstring{$N$}{N}-Point Uniqueness}\label{sec:npt}
We now turn to the primary strength of our bootstrap assumptions: they allow us to uniquely bootstrap the amplitudes of string theory for an {\it arbitrary} number of external particles. 

\subsection{Review of \texorpdfstring{$N$}{N}-point string amplitudes}
We first  review the form of the $N$-point string amplitude.\footnote{Here, we define the open string amplitude as in Ref.~\cite{Arkani-Hamed:2024nzc}, as the Koba--Nielsen disk integral~\cite{Koba:1969rw} describing external massless scalars. To turn this into the tachyon amplitude of the bosonic string, simply send $X_{i,j}\rightarrow X_{i,j}-1$, while to recover the superstring amplitude for gauge bosons, one combines the disk integrals with Yang--Mills amplitudes through the standard KLT product~\cite{Cheung:2017ems,Broedel:2013tta,Kawai:1985xq}. At four-point, this becomes a single, universal kinematic prefactor. This operation provides a sense of invertibility of the gluon-to-scalar transmutation operation defined in App.~\ref{app:gauge}, allowing us to go back from our scalar amplitude to the scattering of gauge bosons. While the disk integral alone, with massless external states---dubbed $Z$-theory~\cite{Carrasco:2016ldy}---has recently been shown to violate partial-wave unitarity beyond four-point on certain massive factorization channels~\cite{Backus:2026qdp}, this will not pose a problem for us, as we will use unitarity only for factorization on a single massless propagator.}
The open string amplitude at tree level can be written as a Koba--Nielsen integral on the disk~\cite{Koba:1969rw}, with moduli $z_i$, ordered with $z_1<z_2<\cdots<z_N$:
\be
A_N^{\rm str}(X) = \int {\rm d}\Omega_N \prod_{i<j} u_{i,j}^{X_{i,j}}, \label{eq:KN}
\ee
in terms of the $u$-variables~\cite{BardakciRuegg,ChanTsou,Gross:1969db,Koba:1969rw}, the cross-ratios
\be u_{i,j} = \frac{z_{i-1,j} z_{i,j-1}}{z_{i,j}z_{i-1,j-1}} \in [0,1],\label{eq:ucross}
\ee
where $z_{i,j} = z_i - z_j$. The $u$-variables satisfy the $u$-equations,
\be
u_{i,j} + \prod_{(i',j')\cap (i,j)} u_{i',j'} = 1, \label{eq:ueqs}
\ee
where one draws an $N$-gon and associates a $u$-variable to each chord $(i,j)$ interior to the $N$-gon, with the product in Eq.~\eqref{eq:ueqs} over any chord $(i',j')$ that intersects $(i,j)$.
The product in Eq.~\eqref{eq:KN} is similarly over all $i<j$ forming a chord $(i,j)$.
These $u$-variables have seen a resurgence of recent interest in the context of binary geometry~\cite{BinGeom,CountProblem,Arkani-Hamed:2019mrd,Gluons,Zeros,Splits,Arkani-Hamed:2024nzc}.
The positive measure in the string amplitude in Eq.~\eqref{eq:KN} is
\be 
\begin{aligned}
{\rm d}\Omega_N &= \frac {{\rm d}^N z}{{\rm SL}(2,\mathbb{R})} \frac{1}{z_{2,1}z_{3,2}\cdots z_{N,N-1} z_{N,1}} \\& = \frac{{\rm d}z_2 {\rm d}z_3 \cdots {\rm d}z_{N-2}}{z_2 \prod_{i=2}^{N-2}z_{i+1,i}}, \label{eq:KNmeas}
\end{aligned}
\ee
where in the second line we used ${\rm SL}(2,\mathbb{R})$ symmetry to fix $z_1=0,z_{N-1}=1,z_N=\infty$.
As we have noted, a sufficient condition for convergence of the integral in Eq.~\eqref{eq:KN} is that ${\rm Re}\,X_{i,j}>0$, and it can be defined elsewhere via analytic continuation.\footnote{At $N=4$, a closed form of the analytically continued amplitude was found by Euler in the form of the beta integral; the case of $N=5$ was recently accomplished in Ref.~\cite{Arkani-Hamed:2024nzc}.}

\subsection{Recursion of the \texorpdfstring{$N$}{N}-point measure}
In this section, we  use the skinny zeros to derive a recursion relation for the support of the measure in the $N$-point amplitude. By Complete Monotonicity, our assumption~\ref{cond2},  the $N$-point amplitude can be  written as some integral, with unknown measure, over a space of $N(N-3)/2$ dimensions as in Eq.~\eqref{eq:measn}.
It will therefore be useful to first constrain the unknown $N$-point measure ${\rm d}\mu_N(x)$ in terms of that at $(N-1)$-point.
To do so, we will use the zeros of the amplitude guaranteed by Gauge Theory Descent,  which in a generalization of the construction in Sec.~\ref{sec:constraining4} will yield integral constraints on the measure.

For $N\geq5$, on the support of the kinematics in Eq.~\eqref{eq:u0n}, rearranging Eq.~\eqref{eq:pipj} we have that $X_{2,j}  = X_{1,j} - X_{1,3}$, for $3\leq j \leq N-1$, and $X_{2,N} = -X_{1,3}$.
As in Eq.~\eqref{eq:M4delta}, let us approach the region of support for Eq.~\eqref{eq:u0n} from the convergent Euclidean region where ${\rm Re}\,X_{i,j}>0$; for some fixed numbers $\epsilon,\hat X_{i,j} > 0$ and nonzero $k\in \mathbb{R}$, we choose 
\be 
\begin{aligned}
X_{1,3} &= \epsilon + ik, & X_{2,N} &= \epsilon - ik, \\
X_{1,j} &= \hat X_{2,j},&  X_{2,j} &= \hat X_{2,j} - ik, \;\;\,j\in [4,N-1]\\
X_{i,j} &= \hat X_{i,j}\;\;\; \mathrlap{\text{for the rest of the basis.}}
\end{aligned}\label{eq:Xhat}
\ee 
Then we have a controlled approach to Eq.~\eqref{eq:u0n}, with $p_1\cdot p_j = 0$, $4\leq j\leq N-2$, and $p_1 \cdot p_3 = p_1 \cdot p_{N-1} = -\epsilon/2$.
Since $X_{1,3}$ and $X_{2,N}$ cannot both occur as propagators in the same planar tree diagram, they appear as distinct poles in the limit of $\epsilon,k\rightarrow 0$, so Eq.~\eqref{eq:factorization} implies
\be
A_N(X) = \frac{R_+(\epsilon,k,\hat X)}{\epsilon+ik} + \frac{R_-(\epsilon,k,\hat X)}{\epsilon-ik} + B(\epsilon,k,\hat X) ,\label{eq:Ank}
\ee
where by locality $R_\pm$ and $B$ are functions that are regular around $\epsilon,k=0$.
The zeros condition in Eq.~\eqref{eq:u0n} then becomes $R_+(0,k,\hat X) - R_-(0,k,\hat X) = -ik B(0,k,\hat X)$, so $R_+(0,0,\hat X) = R_-(0,0,\hat X)$, which by factorization equals $A_{N-1}(\hat X)$ per Eq.~\eqref{eq:factorization}.
Then just as in Eq.~\eqref{eq:M4delta}, on our chosen kinematic invariants,
\be 
\lim_{\epsilon\rightarrow 0^+} A_N(X(\epsilon,k,\hat X))  = 2\pi \delta(k)A_{N-1}(\hat X).\label{eq:Mndelta}
\ee

Now, in parallel with Eq.~\eqref{eq:vars4}, we redefine the dummy variables of the measure space $x_I$ as follows:
\be 
\begin{aligned}
r &= x_{1,3} - \sum_{j=4}^N x_{2,j}, \\
\hat x_{2,j} &= x_{1,j} + x_{2,j},\;\;\,j\in [4,N-1]
\\ \hat x_{i,j} &= x_{i,j} \;\;\;\mathrlap{\text{for the rest of the basis.}}
\end{aligned}\label{eq:varsn}
\ee
In these new variables, and on our kinematic choices in Eq.~\eqref{eq:Xhat}, Eq.~\eqref{eq:measn} becomes 
\be\hspace{-0.5mm}
A_N =  \int_{x_I\geq 0} \! e^{-i k r - \hat x_J(x_I) \hat X_J} e^{-\epsilon(x_{1,3}+x_{2,N})}{\rm d}\mu_N(x_I),\hspace{-0.5mm}
\ee
where $\hat X_J$ runs over the basis of planar Mandelstams for $A_{N-1}$ with particle labels $2,\ldots,N$; we similarly restrict $\hat x_J$ to these variables hereafter.
Comparing with Eq.~\eqref{eq:Mndelta}, again using nonnegativity of the measure to take the $\epsilon\rightarrow 0^+$ limit, by Fourier uniqueness we have\footnote{Specifically, defining ${\rm d}\hat \mu_N(x_I) = e^{-\hat x_J (x_I)\hat X_J}{\rm d}\mu_N(x_I)$ for fixed $\hat X_J$, and with Eq.~\eqref{eq:Mndelta} providing the factor of $A_{N-1}(\hat X)$ relative to Eq.~\eqref{eq:M4delta}, the argument for Eq.~\eqref{eq:int} given in App.~\ref{app:measure} applies immediately to rigorously derive Eq.~\eqref{eq:intN} as well. }
\be
\begin{aligned}
& \int_{x_I\geq 0} \phi(r(x_I)) e^{-\hat x_J(x_I) \hat X_{J}} {\rm d}\mu_N(x_I) \\&= A_{N-1}(\hat X)\int_{r\in \mathbb{R}} \phi(r){\rm d}r
\end{aligned}\label{eq:intN}
\ee
for an arbitrary test function $\phi$.
Substituting $A_{N-1} = \int_{\hat x_I \geq 0} e^{-\hat x_I \hat X_I} {\rm d}\mu_{N-1}(\hat x_I)$ from Eq.~\eqref{eq:measn}, uniqueness of the Laplace transform yields\footnote{It would be interesting to relate this to the tower of soft theorems.}
\be
\begin{aligned}
&\int_{x_I \geq 0} f(r(x_I),\hat x_J(x_I)){\rm d}\mu_N(x_I) \\&= \int_{r\in \mathbb{R}}{\rm d}r\int_{\hat x_J \geq 0} {\rm d}\mu_{N-1}(\hat x_J)\,f(r,\hat x_J)
\end{aligned}\label{eq:recursion}
\ee
for an arbitrary test function $f$, giving us a recursive definition of the measure at $N$-point in terms of that at $(N-1)$-point.
More precisely, Eq.~\eqref{eq:recursion} gives us the {\it projection} of the measure: ${\rm d}\mu_N$, integrated over the remaining $N-3$ variables not contained in $(r,\hat x_I)$, equals ${\rm d}r\,{\rm d}\mu_{N-1}$.

\subsection{Constraining the measure's support}\label{sec:ueqs}
Let us now use our bootstrap assumptions, along with an inductive argument, to constrain the domain of support for the $N$-point measure.
Remarkably, we will find that the full intricate structure of the $u$-equations in Eq.~\eqref{eq:ueqs} arises mechanically from Eq.~\eqref{eq:measn} and the recursion relation in Eq.~\eqref{eq:recursion} that we derived via unitarity and Gauge Theory Descent  in Eq.~\eqref{eq:u0n}. 
As at four-point, let us redefine our integration variables via $v_{i,j} = e^{-x_{i,j}}$ and $\hat v_{i,j} = e^{-\hat x_{i,j}}$, so by Eq.~\eqref{eq:varsn}, $\hat v_{2,j} = v_{1,j} v_{2,j}$ ($4\leq j\leq N-1$), and $\hat v_{i,j} = v_{i,j}$ for the rest, so
\be
A_{N-1}(\hat X) = \int_{\hat x_I\geq 0} \prod_{i<j} \hat v_{i,j}^{\hat X_{i,j}}{\rm d}\mu_{N-1}(\hat x),\label{eq:Mn-1pre}
\ee
where the product is over all of the $(N-1)(N-4)/2$ variables in the basis. At this point, the measure is still unknown, and this is not as yet a worldsheet integral, which would be over $N-4$ variables. 

We now proceed by induction. Suppose that we have $A_{N-1} = A_{N-1}^{\rm str}$ for some $N-1\geq 4$, which means that
\be
A_{N-1}(\hat X) = \int {\rm d}\Omega_{N-1}\prod_{i<j} \hat u_{i,j}^{\hat X_{i,j}}\label{eq:Mn-1}
\ee
for the $u$-variables $\hat u_{i,j}$ satisfying the $(N-1)$-point $u$-equations from Eq.~\eqref{eq:ueqs} and the Koba--Nielsen measure in Eq.~\eqref{eq:KNmeas}.
Comparing Eqs.~\eqref{eq:Mn-1pre} and \eqref{eq:Mn-1}, uniqueness of the Laplace transform then guarantees that the measure ${\rm d}\mu_{N-1}(\hat x)$ must only have support in $\hat x$-space on the hypersurfaces where the $\hat v_{i,j}$ satisfy these same $(N-1)$-point $u$-equations, $\hat v_{i,j} + \prod_{(i',j')\cap (i,j)} \hat v_{i',j'} = 1$, i.e., $\exp(-\hat x_{2,4}) + \exp(-\sum_{j=5}^N \hat x_{3,j}) = 1$, 
and so on. The precise analogy with Eq.~\eqref{eq:expxy} is apparent. 
On this subspace, again by Laplace uniqueness, the two measures match, ${\rm d}\mu_{N-1}(\hat x_I)|_{\text{$u$-eqs.}} = {\rm d}\Omega_{N-1}$,
where on the right-hand side one should identify the $\hat v_I = e^{-\hat x_I}$ with the cross-ratios in Eq.~\eqref{eq:ucross}.

Let us now assemble the $N$-point measure. Choose any chord $(i,j)$ of the momentum $N$-gon such that $i,j\not\in \{1,2\}$. 
Contracting the edge $(1,2)$ corresponds to the $X_{1,3}\rightarrow 0$ factorization channel, bringing us from the $N$-gon $(1,2,\ldots,N)$ to the $(N-1)$-gon $(2,3,\ldots,N)$ for $A_{N-1}$. 
Associated to $(i,j)$ are the $v$-variables $v_{i,j} = \hat v_{i,j}$ for the $N$-gon and $(N-1)$-gon, respectively. Of the chords crossing $(i,j)$, the only ones whose $v$-variables are different when going from the $N$-gon to the $(N-1)$-gon are $(1,k)$ and $(2,k)$, which just become $\hat v_{2,k} = v_{1,k} v_{2,k}$. 
By Eq.~\eqref{eq:recursion} and positivity of ${\rm d}\mu_N$, the inductive hypothesis that ${\rm d}\mu_{N-1}$ is supported only on the $u$-equations for the $\hat v$-variables means that, in the momentum $N$-gon for $A_N$, the measure ${\rm d}\mu_N$ has support only where $v$-variables {\it also} satisfy the $u$-equations in Eq.~\eqref{eq:ueqs}, 
\be
v_{i,j} + \prod_{(i',j') \cap(i,j)} v_{i',j'} = 1. \label{eq:veqs}
\ee
Repeating this argument for every cyclic relabeling gives the $u$-equation for every chord: for $N\geq5$, given a chord $(i,j)$, there exists $m$ such that $i,j\not\in\{m,m+1\}$, and one can cyclically relabel the vertices such that $m=1$, thereby reducing to our setup above.
Thus we write $v_{i,j}$ as $u_{i,j}$ hereafter.
That this structure emerges automatically from a much larger-dimensional integral in Eq.~\eqref{eq:measn} as a consequence of factorization, and without assuming a worldsheet, is remarkable.

\subsection{Bootstrapping the \texorpdfstring{$N$}{N}-point amplitude}
We now assemble all the pieces from the previous subsections to arrive at a unique amplitude.
From Complete Monotonicity, the integral form of $A_N$ in Eq.~\eqref{eq:measn}, as a function of $u_{i,j} = e^{-x_{i,j}}$, is
\be 
A_N = \int {\rm d}\mu_N \prod_{i<j}u_{i,j}^{X_{i,j}}.\label{eq:finalpre}
\ee
As we showed in Sec.~\ref{sec:ueqs}, the $u_{i,j}$ satisfy the $N$-point $u$-equations by Eq.~\eqref{eq:veqs}, which result in all of the $u$-variables being constrained between $0$ and $1$ and the dimensionality of the independent integration variables in Eq.~\eqref{eq:finalpre} being reduced from $N(N-3)/2$ to $N-3$.
We can now change variables from $u_I$ to $(r,\hat u_I)$ via Eq.~\eqref{eq:varsn}.
This rewriting of variables is bijective, which we can see as follows.
In terms of our $u$-variables, from Eq.~\eqref{eq:varsn}, \vspace{-1mm}
\be 
\vspace{-1mm}
r = -\log u_{1,3} + \log\prod_{j=4}^N u_{2,j}  = \log[(1-u_{1,3})/u_{1,3}],
\ee
using the $u$-equations in the final expression. Fixing $z_N = \infty$, $z_2 = 0$, and $z_3 = 1$ using ${\rm SL}(2,\mathbb{R})$ invariance, we have the cross-ratio $(z_{N,3}z_{1,2})/(z_{1,3}z_{N,2}) = z_1/(z_1 - 1)$,
which we identify with $u_{1,3}$ according to Eq.~\eqref{eq:ucross}, giving $z_1=-e^{-r}$. Thus, $r$, $z_1$, and $u_{1,3}$ are interchangeable.
Meanwhile, on our gauge choice for $z_2$, $z_3$, and $z_N$, we have by Eqs.~\eqref{eq:ucross} and \eqref{eq:varsn} that $e^{-\hat x_{2,j}} = \hat u_{2,j} = z_{j-1}/z_j$,
so $z_j = \exp(\sum_{k=4}^j \hat x_{2,k})$ for $4\leq j\leq N-1$.
Thus, $(r,\hat u_{2,j})$ define the independent $N$-point disk moduli $(z_1,z_j)$ for $j\in [4,N-1]$, which by Eq.~\eqref{eq:ucross} define the $u$-variables. The converse is immediate, since the $u_I$ fix the $z_i$, in terms of which we have explicit formulas for $\hat u_I$ and $r$.
The one-to-one correspondence between the $(r,\hat u_I)$ and $u_I$-variables, modulo ${\rm SL}(2,\mathbb{R})$, is crucial, since it means that the projected measure constraint in Eq.~\eqref{eq:recursion}, writing an integral over the $N$-point measure in terms of that at $(N-1)$-point, uniquely determines the full $N$-point measure.

Thus Eq.~\eqref{eq:finalpre} can be regarded as an integral over $(r,\hat u)$. The inductive hypothesis $A_{N-1} = A_{N-1}^{\rm str}$ gives us an expression for ${\rm d}\mu_{N-1}$ as just the $(N-1)$-point Koba--Nielsen measure, so by the recursive expression we derived in Eq.~\eqref{eq:recursion}, we have\vspace{-1mm}
\be
\vspace{-1mm}
A_N(X) = \int_{r\in \mathbb{R}} {\rm d} r \int {\rm d}\Omega_{N-1} \prod_{i<j} u_{i,j}(r,\hat x)^{X_{i,j}}, 
\ee
where ${\rm d}\Omega_{N-1}$ is a function of the $(N\,{-}\,1)$-point $z$-variables in Eq.~\eqref{eq:ucross} for $\hat u = e^{-\hat x}$.
But from Eq.~\eqref{eq:KNmeas}, we observe that the Koba--Nielsen measure in the string worldsheet integrals at $(N-1)$-point  for $(2,\ldots,N)$ and at $N$-point for $(1,\ldots,N)$ are related by\vspace{-1mm}
\be 
\vspace{-1mm}
{\rm d}\Omega_N = {\rm d}z_1 \frac{z_{N,2}}{z_{2,1} z_{N,1}}{\rm d}\Omega_{N-1}=-\frac{{\rm d}z_1}{z_1} {\rm d}\Omega_{N-1},
\ee
using our gauge choices for $z_2$, $z_3$, and $z_N$ in the second equality.
Using the identification above, we have ${\rm d}r = -{\rm d}z_1/z_1$.
We therefore find that ${\rm d}r\,{\rm d}\Omega_{N-1} = {\rm d}\Omega_N$, so our amplitude's measure ${\rm d}\mu_N$ in Eq.~\eqref{eq:measn} turns out to be {\it precisely} a delta function restricting us to the $u$-equation subspace times the Koba--Nielsen measure of the string. That is, $A_{N-1} = A_{N-1}^{\rm str}$ implies that
\be
A_N(X) = \int {\rm d}\Omega_N \prod_{i<j} u_{i,j}^{X_{i,j}} = A_N^{\rm str}(X),
\ee
which is exactly the string amplitude in Eq.~\eqref{eq:KN}!

\bigskip

{\noindent \it Acknowledgments:} 
We thank Carolina Figueiredo for conversations.
This work  was supported by the U.S. Department of Energy (DE-SC/0007870), by the Simons Foundation (602883), by the Simons Collaboration on Celestial Holography, and by the Simons Investigator in Physics Award (MP-SIP-0001737). Astra and OpenAI internal models were used in this project's development. The mathematical and physical arguments in the text of this paper are fully human-written. 

\renewcommand{\bibsection}{\section*{\refname}}
\bibliographystyle{goodbib}
\bibliography{uniqueness_npt}

\newpage

\appendix

\section{Gauge Invariance and Zeros}\label{app:gauge}
We now substantiate the claim that the zeros in Eq.~\eqref{eq:u0n} are implied by requiring that our scalar amplitudes $A_N$ are, in a precise sense, proxies for gauge theory amplitudes.
We note that Eq.~\eqref{eq:u0n} corresponds to a subset of the ``hidden zeros'' of the amplitude, specifically, those corresponding to the so-called ``skinny'' rectangles in the kinematic mesh~\cite{Zeros}; indeed, the full set of hidden zeros, beyond those in Eq.~\eqref{eq:u0n}, can be enforced by imposing the BCJ relations of the double copy~\cite{Bartsch:2024amu}. However, we will not need to assume any of this structure.

For a Lorentz scalar built from the contraction of some vectors $u$ and $v$, we define a derivative $\partial_{uv} = \partial/\partial(u\cdot v)$. For some amplitude $\hat A_N(p_i,e_i)$ describing the color-ordered scattering of $N$ gauge bosons in the planar limit as a function of momenta $p_i$ and polarizations $e_i$, following Ref.~\cite{Cheung:2017ems} we define  transmutation operators, namely the trace operator ${\cal T}_{ij} = \partial_{e_i e_j}$ and the insertion operator ${\cal T}_{ijk} = \partial_{p_i e_j} - \partial_{p_k e_j}$.
The action of these operators is clear: ${\cal T}_{ij}$ removes two polarizations, decreasing the spin of particles $i$ and $j$ by $1$, transmuting each from a gluon into a biadjoint scalar.
Similarly, ${\cal T}_{ijk}$ turns the gluon $j$ into a biadjoint scalar and reorders the amplitude, inserting $j$ between particles $i$ and $k$.
Acting on all of the gluons in $\hat A$, we have a full biadjoint scalar amplitude, where the two color traces comprise our original color ordering along with the ordering fixed by our transmutation operators.
Choosing the latter such that the two orderings are the same, we have an amplitude for a single-trace adjoint scalar theory, like the $Z$-theory amplitudes~\cite{Carrasco:2016ldy} studied as representations of string scattering in the literature.
That is, defining
\be
{\cal T}[\sigma] = {\cal T}_{\sigma_1\sigma_N} \prod_{i=2}^{N-1} {\cal T}_{\sigma_{i-1}\sigma_i\sigma_N}\label{eq:TT}
\ee
as in Ref.~\cite{Cheung:2017ems}, one has a precise relation between the $Z$-theory amplitudes and those of the open superstring at tree level, 
\be 
{\cal T}[1,2,\ldots,N] \hat A_{\text{open string}} = A_Z.\label{eq:TAA}
\ee
In the main text, in keeping with Refs.~\cite{Arkani-Hamed:2024nzc,Cheung:2025tbr,Arkani-Hamed:2023jwn}, we simply write $A^{\rm str}$ for $A_Z$.
Since partial derivatives commute, the order in which we act with the transmutation operators in the product in Eq.~\eqref{eq:TT} does not matter.

Let us suppose that the amplitudes $A_N$ that we are bootstrapping have the same relationship in Eq.~\eqref{eq:TAA} with some unknown amplitudes $\hat A_N$ describing the scattering of massless gauge bosons. By cyclic rotation, we have ${\cal T}_{N12} {\cal O} \hat A_N\,{=}\, A_N$,
where we define ${\cal O} = {\cal T}_{23} \prod_{i=4}^N {\cal T}_{i-1,i,2}$.
Define an amplitude $\widetilde A_N = {\cal O} \hat A_N$, which describes the scattering of particle 1, a gauge boson, and $N-1$ colored scalars, so our all-scalar amplitude is just $A_N = {\cal T}_{N12} \widetilde A_N$. 

Let us now demand gauge invariance, in particular, the Ward identity on particle 1,
\be 
\hat A_N(e_1 + \lambda p_1) = \hat A_{N} (e_1)
\ee
for all $\lambda$. That is, defining a Ward identity operator ${\cal W}_1 = \sum_{v \in \{p_i,e_i\}} (p_{1} \cdot v)\partial_{v e_1}$ as in Ref.~\cite{Cheung:2017ems}, we have 
\be
{\cal W}_1 \hat A_N = \left.\partial_\lambda \hat A_N(e_1+\lambda p_1)\right|_{\lambda=0} = 0.
\ee 
Since $[{\cal W}_1,{\cal O}] = 0$, we have ${\cal W}_1 \widetilde A_N = 0$ as well, which is also  clear simply by demanding gauge invariance on the mixed scalar-vector amplitude $\widetilde A_N$.

By construction, ${\cal O}$ cannot modify the pole structure of our planar tree-level amplitude $\hat A_N$, so $\widetilde A_N$ has poles only on the planar factorization channels.
Notably, the requirement in Eq.~\eqref{eq:u0n} applies only to nonplanar invariants $p_1 \cdot p_j$, $j=3,\ldots,N-1$, so we can safely impose these kinematics on $\widetilde A_N$.
The only remaining $p_1 \cdot p_j$ are $p_1\cdot p_2=-(p_1 \cdot p_N)$, so the Ward identity demands 
\be
0 = {\cal W}_1 \widetilde A_N = (p_1 \cdot p_2) \partial_{p_2 e_1}\widetilde A_N + (p_1 \cdot p_N) \partial_{p_N e_1} \widetilde A_N .
\ee
We recognize the right-hand side from the definition of the insertion operator as $(p_1 \cdot p_N) {\cal T}_{N12} \widetilde A_N$, so since we generically have $p_1 \cdot p_N \neq 0$, gauge invariance demands that ${\cal T}_{N12} \widetilde A_N = 0$.
But we have already seen that our scalar amplitude satisfies $A_N = {\cal T}_{N12} \widetilde A_N$. Hence, by gauge invariance we indeed have that $A_N=0$ on the kinematics $p_1 \cdot p_j= 0$ for $j=3,\ldots,N-1$, as we imposed in Eq.~\eqref{eq:u0n}.

\section{Measure Form of the Celestial Amplitude}\label{app:celestialmeasure}
Let us give the explicit derivation of Eq.~\eqref{eq:Ahat}, the four-point celestial amplitude expressed as an integral over our measure ${\rm d}\mu(x,y)$.
We take the integral in Eq.~\eqref{eq:A} defining the Mellin transform and rotate the contour counterclockwise, defining $\omega = w e^{i\theta/2}$ and $z = \rho e^{-i\theta}$ for $\theta\in [0,\pi]$, $w>0$, and $\rho \in (0,1)$.
We assume that $\omega^2 h(z) = w^2 e^{i\theta} h(\rho e^{-i\theta})$ has negative real part, so that exponential softness still holds; this is true of the string's exponential behavior, as one can verify from Eq.~\eqref{eq:A4hard}. This decay along the continued contour is additional to softness on the real axis.\footnote{As shown in footnote~\ref{fn:hinf} in the main text, however, this additional softness assumption, and the associated construction with the contour rotation to obtain Eq.~\eqref{eq:Ahat}, is not required to derive Eq.~\eqref{eq:hinf} and uniqueness.}
Thus we have no poles at infinity throughout the rotation through $\theta$; we do not pass through any of the massive $s$-channel poles at $\omega^2 = m^2-i\epsilon$, and on our rotation of $z$ and $\omega$, we have $t=-zs = -\rho w^2 < 0$, so we also avoid the poles at $t=m^2 - i\epsilon$.
Additionally, we choose to work at real $\beta >2$, avoiding the massless pole in $A_4$, which goes like $(1-z)/z\omega^2$ at low energies.
After rotation, for $z\in (-1,0)$,  Eq.~\eqref{eq:A} becomes
\be 
M_4(\beta,z) = e^{i\pi \beta/2} \int_0^\infty \frac{{\rm d}w}{w}w^\beta A_4(-w^2,zw^2).\label{eq:M4pre}
\ee
Exchanging the order of integration after substituting in Eq.~\eqref{eq:meas4}, 
\be \hspace{-2mm}
\begin{aligned}
M_4(\beta,z) &= e^{i\pi \beta/2}\!\!\int\limits_{x,y\geq 0}\!\!\!{\rm d}\mu(x,y) \int_0^\infty \frac{{\rm d} w}{w} w^\beta e^{-w^2(x-zy)} \\
&= \frac{1}{2}\Gamma(\beta/2) e^{i\pi \beta/2} \int\limits_{x,y\geq 0} \frac{{\rm d}\mu(x,y)}{(x-zy)^{\beta/2}}.
\end{aligned}\hspace{-3mm}
\ee
The exchange of integrals was allowed by Tonelli's theorem since the integrand is nonnegative, and the integral over $(x,y)$ converges for $z<0$ and $\beta>2$. While the original contour rotation applied to the region $-1<z<0$, we can analytically continue to all $z<0$, justifying Eq.~\eqref{eq:Ahat}.

The derivation of Eq.~\eqref{eq:h} is then straightforward. At large $\beta$, the large-$w$ scaling of $A_4$ will dominate Eq.~\eqref{eq:M4pre}, so using the exponential form in Eq.~\eqref{eq:exp} and allowing for arbitrary subleading corrections, $A_4(-w^2,zw^2) =  e^{-h(z)w^2+o(w^2)}$ in little-$o$ notation, so 
\begin{equation}\hspace{-1mm}
\begin{aligned}
M_4(\beta,z) &\stackrel{\beta\rightarrow\infty}{=}  e^{i\pi \beta/2}  \int_0^\infty \frac{{\rm d}w}{w}w^{\beta} e^{-h(z)w^2+o(w^2)}  \\
&\stackrel{\phantom{\beta\rightarrow\infty}}{=} \frac{e^{i\pi \beta/2}}{2 h(z)^{\beta/2}} \Gamma(\beta/2)e^{o(\beta)}.
\end{aligned}\hspace{-1mm}
\end{equation}
The $e^{o(\beta)}$ term in the second line can be deduced from the $h(z)^{-\beta/2}$ factor by seeing that the effect of the $o(w^2)$ term is smaller (at large $w$, which dominates at large $\beta$) than any fixed correction to $h(z)$.
Dividing by $e^{i\pi\beta/2}\Gamma(\beta/2)$, raising everything to the $-2/\beta$ power, and taking the large-$\beta$ limit yields Eq.~\eqref{eq:h}.

\section{Four-Point Measure Identity}\label{app:measure}
To rigorously derive Eq.~\eqref{eq:int}, we first define 
\be 
\begin{aligned}
A_\epsilon(k) &= A_4(-\epsilon-ik,-\epsilon+ik) \\&= \int_{x,y\geq 0} e^{-ik(x-y)}e^{-\epsilon(x+y)} {\rm d}\mu(x,y),\label{eq:epsilonamp}
\end{aligned}
\ee
and choose a smooth function $\hat \phi(k)$ with compact support in $k$. By Eq.~\eqref{eq:M4delta}, 
\be 
\lim_{\epsilon\rightarrow 0^+} \int_{\mathbb{R}} {\rm d}k\, \hat \phi(k) A_\epsilon(k) = 2\pi \hat\phi(0). \label{eq:phihat}
\ee
Then defining the Fourier transform,
\be 
 \phi(r) = \frac{1}{2\pi}\int_{\mathbb{R}} {\rm d}k \,\hat\phi(k) e^{-ikr},\label{eq:Fourier}
\ee
and inserting Eq.~\eqref{eq:epsilonamp} yields 
\be
\hspace{-1mm}\int_{\mathbb{R}}\frac{{\rm d}k}{2\pi}\hat\phi(k) A_\epsilon(k) = \int_{x,y\geq 0} \!\!\phi(x-y)e^{-\epsilon(x+y)}{\rm d}\mu(x,y),\hspace{-1mm}\label{eq:sampling}
\ee
where we used Fubini's theorem to swap the $k$ and $(x,y)$ integrals, which applies at fixed $\epsilon\,{>}\,0$ since the absolute value of the integrand integrates to $A_\epsilon(0)\int_{\mathbb{R}}|\hat\phi(k)| \,{\rm d}k/2\pi$ by Eq.~\eqref{eq:epsilonamp}, which is finite for compactly supported $\hat\phi$.

Choosing $\hat \phi(k)$ such that $\phi(r) \geq 0$, the integrand on the right-hand side of Eq.~\eqref{eq:sampling} is pointwise monotonically increasing as $\epsilon\rightarrow 0^+$, converging to $\phi(x-y)$, so monotone convergence gives 
\be
\int_{x,y\geq 0}\phi(x-y)
\,{\rm d}\mu(x,y) = \hat\phi(0) = \int_{\mathbb{R}}\phi(r)\,{\rm d}r,\label{eq:intr}
\ee
where the first equality comes from Eqs.~\eqref{eq:phihat} and \eqref{eq:sampling}, and the second uses the $k=0$ case of the Fourier inverse of Eq.~\eqref{eq:Fourier}, $\hat\phi(k) = \int_{\mathbb{R}} {\rm d}r\,\phi(r)e^{ikr}$.
For nonnegative $\phi(r)$ not identically zero, it must be strictly positive somewhere, so by continuity $\phi(r)\geq C>0$ for some $C$ on some interval $I\subset\mathbb{R}$. Defining $\phi_a(r) = \phi(r-a)$, we have $\phi_a \geq C$ on $I+a$, and the Fourier transform is $\hat\phi_a(k) = e^{ika}\hat\phi(k)$, which is similarly compactly supported and smooth. Hence Eq.~\eqref{eq:intr} applies and we have $\int_{x,y\geq 0}\phi_a(x-y)\,{\rm d}\mu(x,y) = \int_{\mathbb{R}}\phi_a(r)\,{\rm d}r = \int_{\mathbb{R}}\phi(r)\,{\rm d}r$.
Since $\phi_a(x-y) \geq C$ in the strip $x-y\in I+a$ and nonnegative elsewhere, we have a bound for the total weight of the measure in this strip,
\be 
\int_{x-y\in I+a} {\rm d}\mu(x,y) \leq \frac{1}{C}\int_{\mathbb{R}}\phi(r)\,{\rm d}r =F<\infty,\label{eq:Fbound}
\ee
where the bound on the right-hand side, which we dub $F$, is independent of the shift $a$. The integral of $\phi(r)$ over $r$ is finite by Eq.~\eqref{eq:intr}.

Given this bound, we can now generalize. Above, we established the strip bound in Eq.~\eqref{eq:Fbound} for some nonnegative $\phi$, but we can extend this bound to an arbitrary smooth function $f$ as follows.
Dividing the entire real $r$-axis into a sequence of intervals $I_i$, all of fixed size $|I|$, Eq.~\eqref{eq:Fbound} caps the total measure in each strip, yielding
\be 
\int_{x,y\geq 0}|f(x-y)|\,{\rm d}\mu(x,y) \leq F \sum_{i\in \mathbb{Z}}\sup_{r\in I_i}|f(r)|.\label{eq:Fbound2}
\ee

Let us now take an {\it arbitrary} compactly supported, smooth $\hat \phi(k)$.
All such functions are in Schwartz space $\cal S$, the set of all smooth functions  $\varphi\,{:}\;\mathbb{R}\,{\rightarrow}\,\mathbb{C}$ for which $\sup_{x\in \mathbb{R}}|x^m \varphi^{(n)}(x)|$ is finite for all nonnegative integers $m,n$; see Ref.~\cite{stein2003fourier} for a review. 
Since the Fourier transform acts as a bijective mapping on $\cal S$, it follows that $\phi(r)$ is in $\cal S$ as well.
Taking $(m,n) = (2,0)$ in the definition of $\cal S$ above, we have $|\phi(r)| \leq C_0/r^2$ for all $r\neq 0$, defining the finite constant $C_0 = \sup_{r\in \mathbb{R}}|r^2 \phi(r)|$.

We choose to number the intervals $I_i$ consecutively and fix $0 \in I_0$.
Since each interval $|I_i|$ is the same size, the distance from $I_i$ to $0$ grows linearly with $|i|$.
In particular, for $|i|\geq 2$, we have $|r| \geq (|i|-1)|I|\geq |i||I|/2$ for every $r\in I_i$.
Hence, for $|i|\geq 2$, $\sup_{r\in I_i}|\phi(r)|\leq C_1/ i^2$, defining the finite constant $C_1 = 4C_0/|I|^2$. 
The sum $\sum_{i=-1}^1\sup_{r\in I_i}|\phi(r)|$ contains just three terms and equals some finite constant $C_2$ by continuity of $\phi(r)$.
Thus the right-hand side of Eq.~\eqref{eq:Fbound2} for $f=\phi$ is finite:
\be 
\hspace{-1mm}
\sum_{i\in \mathbb {Z}}\sup_{r\in I_i} |\phi(r)| \leq C_2 + \!\!\!\sum_{i\in\mathbb{Z},|i|\geq 2} \frac{C_1}{|i|^2} = C_2 + \frac{\pi^2{-}6}{3}C_1.
\hspace{-1mm}\label{eq:stripsum}
\ee
An analogous bound holds for any Schwartz function $\varphi(r)$, since we did not use compact support of the Fourier transform to derive Eq.~\eqref{eq:stripsum}, once $\phi$ was established as a Schwartz function.

Let us now take $\epsilon\rightarrow 0^+$ in Eq.~\eqref{eq:sampling}.
We first collect some facts: we have $|\phi(x-y)e^{-\epsilon(x+y)}|\leq |\phi(x-y)|$ for $x,y\geq 0$, the bound in Eq.~\eqref{eq:Fbound2} for $f=\phi$ is finite so the function is integrable, and the integrand in Eq.~\eqref{eq:sampling} converges to $\phi(x-y)$.
Hence, Lebesgue's dominated convergence theorem applies, and so 
\be 
\begin{aligned}
&\int_{x,y\geq 0}\phi(x-y)\,{\rm d}\mu(x,y) \\&= \lim_{\epsilon\rightarrow 0^+}\int_{x,y\geq 0}\phi(x-y)e^{-\epsilon(x+y)}{\rm d}\mu(x,y).
\end{aligned}
\ee
Putting this result together with Eqs.~\eqref{eq:sampling}, \eqref{eq:phihat}, and the inverse of the Fourier transform in Eq.~\eqref{eq:Fourier} at $k=0$ yields
\be 
\int_{x,y\geq 0}\phi(x-y)\,{\rm d}\mu(x,y) = \int_{\mathbb{R}}\phi(r)\,{\rm d}r\label{eq:almost}
\ee
for any smooth, compactly supported $\hat\phi(k)$, no longer with a sign restriction on $\phi(r)$.
We can straightforwardly generalize further, to any Schwartz function $\hat\phi(k)$, as follows. Take $\hat \phi$ and cut it off for $|k|>K$ using some smooth multiplicative envelope function $\chi(k/K)$, defining $\hat\phi_K(k) = \chi(k/K)\hat\phi(k)$ to have compact support $|k|\leq 2K$, such that when $|k|\leq K$ we have $\hat\phi_K(k) = \hat\phi(k)$.
Thus,
\be 
\begin{aligned}
\int_{x,y\geq 0}\phi_K(x-y)\,{\rm d}\mu(x,y) &= \hat\phi_K(0) \\&= \hat\phi(0) = \int_{\mathbb{R}}\phi(r)\,{\rm d}r.\label{eq:phiK}
\end{aligned}
\ee
Let us now take the $K\rightarrow\infty$ limit.
The right-hand side of Eq.~\eqref{eq:phiK} is $K$-independent, while on the left-hand side, we can apply the strip bound in Eq.~\eqref{eq:Fbound2} to the Schwartz function $f_K = \phi_K - \phi$.
A bound analogous to Eq.~\eqref{eq:stripsum} then gives
\be \postdisplaypenalty=10000\relax\hspace{-1.25mm}
\left|\int_{x,y\geq 0}\!\!\!\!\!\!f_K(x\,{-}\,y)\,{\rm d}\mu(x,y)\right|\,{\leq}\, F\!\left(\!C_{2,K} \,{+}\, \frac{\pi^2{-}6}{3}C_{1,K}\!\right)\hspace{-1.25mm}\label{eq:errorf}
\ee
for some $K$-dependent, nonnegative constants $C_{1,K}$ and $C_{2,K}$.
In particular, using the definitions above, we have
\be 
\begin{aligned}
C_{1,K} &= \frac{4}{|I|^2}\sup_{r\in\mathbb{R}}|r^2 f_K(r)| \\
C_{2,K} &= \sum_{i=-1}^1 \sup_{r\in I_i}|f_K(r)|\leq 3 \sup_{r\in \mathbb{R}}|f_K(r)|.
\end{aligned}
\ee
As we take $K$ large, the limit $\hat\phi_K\rightarrow\hat\phi$ occurs within ${\cal S}$, since $\hat \phi$ is Schwartz and by definition $\hat \phi_K$ only differs from $\hat\phi$ in its tail for $|k|>K$, where it rapidly decays to zero.
Using bijectivity and continuity the Fourier transform on Schwartz space~\cite{Rudin}, we have that the limit $f_K \rightarrow 0$ also proceeds through Schwartz space, so by definition $C_{1,K}$ and $C_{2,K}$ both limit to zero.
Hence, the error estimate in Eq.~\eqref{eq:errorf} goes to zero and the large-$K$  limit of the left-hand side of Eq.~\eqref{eq:phiK} becomes the integral over $\phi(x-y)$.
We thus find that Eq.~\eqref{eq:almost} holds for all Schwartz test functions $\phi$.

As shown in Theorem~6.22 of Ref.~\cite{lieb2001analysis}, the value of a measure when integrated against smooth test functions with compact support (a subset of Schwartz functions) uniquely defines the measure's integral against {\it arbitrary} integrable test functions.
Thus, Eq.~\eqref{eq:almost} holds for arbitrary integrable test functions $\phi$ as claimed in Eq.~\eqref{eq:int}.

\end{document}